\documentclass[9pt,twocolumn,twoside]{opticajnl}
\journal{opticajournal}
\setboolean{shortarticle}{false}
\setboolean{displaycopyright}{false}
\dates{}
\doi{}
\usepackage{amsthm}
\usepackage{braket}
\usepackage{bm}
\usepackage{multirow}
\usepackage{array}
\usepackage{balance}
\usepackage{soul}
\soulregister{\cite}{7}
\soulregister{\ref}{7}
\theoremstyle{plain}

\theoremstyle{definition}

\let\manuscriptbibliographystyle\bibliographystyle
\renewcommand{\bibliographystyle}[1]{\manuscriptbibliographystyle{sn-nature}}
\setcitestyle{super,open={},close={}}
\hypersetup{colorlinks=true,citecolor=blue,urlcolor=blue,linkcolor=blue}
\makeatletter
\xpatchcmd{\@maketitle}{\vskip50pt}{\vskip20pt}{}{}
\makeatother

\AtBeginEnvironment{thebibliography}{\interlinepenalty=10000}
\usepackage{lineno,dcolumn,bbding,mathrsfs,cuted,tikz}
\usetikzlibrary{matrix,fit}

\title{High-rate quantum access network with discrete modulation}

\author[1,$\dagger$]{\mbox{Yan Pan}}
\author[2,$\dagger$]{\mbox{Jiale Mi}}
\author[2]{\mbox{Yiming Bian}}
\author[1]{\mbox{Heng Wang}}
\author[2]{\mbox{Xuesong Xu}}
\author[2]{\mbox{Lu Fan}}
\author[1]{\mbox{Yang Li}}
\author[1]{\mbox{Jie Yang}}
\author[3]{\mbox{Lin Jiang}}
\author[1]{\mbox{Yun Shao}}
\author[1]{\mbox{Wei Huang}}
\author[2]{\mbox{Song Yu}}
\author[3]{\mbox{Lianshan Yan}}
\author[2,4,*]{\mbox{Yichen Zhang}}
\author[1,*]{\mbox{Bingjie Xu}}
\affil[1]{National Key Laboratory of Security Communication, Institute of Southwestern Communication, Chengdu, 610041, China}
\affil[2]{State Key Laboratory of Information Photonics and Optical Communications, School of Electronic Engineering, Beijing University of Posts and Telecommunications, Beijing, 100876, China}
\affil[3]{Center for Information Photonics \& Communications, School of Information Science and Technology, Southwest Jiaotong University, Chengdu, 611756, Sichuan, China}
\affil[4]{Beijing Key Laboratory of Optical Quantum Information Network, Beijing University of Posts and Telecommunications, Beijing 100876, China}
\affil[*]{Corresponding authors: zhangyc@bupt.edu.cn; xbjpku@163.com}
\affil[$\dagger$]{These authors contributed equally to this work.}

\begin{abstract}
Quantum key distribution (QKD) generates information-theoretic secure keys and is emerging as a leading solution for long-term secure communications.
As QKD advances toward ultra-high-speed, large-scale networks, discrete modulation has become an attractive approach for quantum access networks owing to its hardware compatibility. 
However, existing discrete-modulated protocols rely on semidefinite programming (SDP) for security analysis, whose computational complexity grows rapidly with both constellation order and the number of network nodes, hindering the efficient evaluation of higher-order modulation formats and the practical deployment of high-rate quantum access networks.
Here, based on a passive optical network architecture, we propose and experimentally demonstrate a discrete-modulated continuous-variable quantum access network protocol, which supports high-order modulation while enabling parallel and independent secret-key generation for all users in high-speed systems.
We establish an efficient security framework that avoids complex SDP-based optimization and relies solely on the uncertainty principle constraint to derive a tight lower bound on the secret key rate. 
Moreover, this framework decouples the computational complexity from the constellation cardinality, enabling tight security analysis of arbitrary higher-order constellations and achieving performance approaching that of Gaussian-modulated protocols.
Experimentally, we increase the system signal repetition rate to 1.5 GBaud and employ probabilistically shaped 256-QAM modulation, achieving a 16-node quantum access network over 11 km single mode fiber with an average per-user key rate of 2.872 Mbps. 
The results demonstrate a practical route toward scalable high-rate quantum access networks by enabling higher-order constellations through efficient security analysis, addressing the “last mile” challenge in QKD deployment.

\end{abstract}

\begin{document}
\maketitle
\section*{Introduction}

The rapid evolution and ubiquitous application of information technology have brought information security challenges to the forefront. In particular, the advent of novel computing paradigms, such as quantum computing, poses a severe threat to existing information security infrastructures. As a vital branch of quantum information science, quantum key distribution (QKD) \cite{Bennett_BB84_1984, gisin2002quantum, pirandola2020advances,xu2020secure} relies on fundamental quantum mechanical principles to achieve information-theoretic security in key distribution. Consequently, QKD has emerged as a core technology for mitigating quantum threats and constructing next-generation secure communication architectures. 
Among various schemes, continuous-variable QKD (CV-QKD) \cite{weedbrook2004quantum, weedbrook2012gaussian} stands out for its high compatibility with standard telecom components \cite{guo2021toward, zhang2024continuous} and its potential for high performance over metropolitan distances \cite{jouguet2013experimental, pirandola2015high, zhang2019continuous, zhang2020long, jain2022practical, wang2025high}, making it an attractive candidate for widespread application of quantum metropolitan area network (QMAN). 
A QMAN consists of numerous point-to-point (P2P) and point-to-multipoint (P2MP) connections. P2P connections are deployed primarily for core-layer key exchange, striving for ultimate transmission distances and secret key rates. Currently, P2P CV-QKD systems have been extensively researched and have achieved significant breakthroughs. 
Recent experiments have demonstrated gigabit-per-second secret key rate (SKR) over 10-km fiber links and megabit-per-second rate over 100-km fiber links \cite{wang2025high, ng2026gigabit}.
Conversely, P2MP connections facilitate key exchange for a massive number of access users (commonly referred to as a quantum access network, QAN), optimizing for high concurrency and cost-effectiveness.

QAN plays a crucial role as the “last mile” in QKD networks. It was initially proposed within the discrete-variable framework \cite{townsend1997quantum,peev2009secoqc, sasaki2011field, dynes2019cambridge, aguado2019engineering} and later extended to the continuous-variable domain, where Gaussian-modulated QAN protocols have subsequently been proposed and validated through a series of experiments \cite{huang2021realizing, xu2023round, hajomer2024passive, qi2024experimental, xu2025ofdm,pan2025high,xu2026polychromatic}. Particularly, a recent protocol has broken previous limitations in security analysis, enabling end-to-end secure key distribution with improved key rates \cite{bian2026approaching}, representing significant progress in this field.

Nevertheless, practical Gaussian modulation places stringent demands on hardware, particularly on digital-to-analog converter (DAC) resolution \cite{jouguet2012analysis}. As the symbol rate increases, the finite resolution of practical devices becomes an increasingly critical constraint, limiting the achievable performance and emerging as a major bottleneck for high-speed QANs. In contrast, discrete-modulated (DM) schemes \cite{li2018user, lin2019asymptotic, ghorai2019asymptotic} eliminate the need to prepare thousands of coherent states to simulate continuous modulation, allowing straightforward implementation and being more hardware-friendly for experimental setups. Recent studies have investigated the DM approach for QANs \cite{kanitschar2024security, kanitschar2024composable}, producing preliminary theoretical proposals and experimental demonstrations. However, existing security analysis based on semi-definite programming (SDP) exhibits prohibitively high computational complexity \cite{lin2019asymptotic, kanitschar2023finite}, resulting in low achievable secret key rates in multi-user scenarios.

In this paper, we propose a highly efficient P2MP CV-QAN protocol with discrete modulation that enables multi-user parallel and independent key generation with higher-order constellations. Specifically, we decouple the computational complexity of the security analysis from the constellation cardinality and, by imposing one single uncertainty principle constraint, establish a tight lower bound on the secret key rate. Using no more than 256 coherent states, it can approximate the performance of Gaussian-modulated protocols.
We experimentally verified the high performance of this protocol. The system is configured with a signal repetition frequency to 1.5 GBaud and a transmission distance of 11 km. In the case of 64-QAM, the single-user asymptotic secret key rates are 16.171 Mbps for a 4-node network, 4.882 Mbps for an 8-node network, and 0.517 Mbps for a 16-node network. While in the case of 256-QAM, the average single-user key rates are 21.480 Mbps for a 4-node network, 6.957 Mbps for an 8-node network, and 2.872 Mbps for a 16-node network.
The results show that this scheme offers improved scalability and reduced computational overhead, providing a practical path toward ultra-high-speed QANs.

\section*{Results}

\subsection*{Discrete-modulated CV-QAN protocol}

\begin{figure}[t]
\centering
\includegraphics[width=0.48\textwidth]{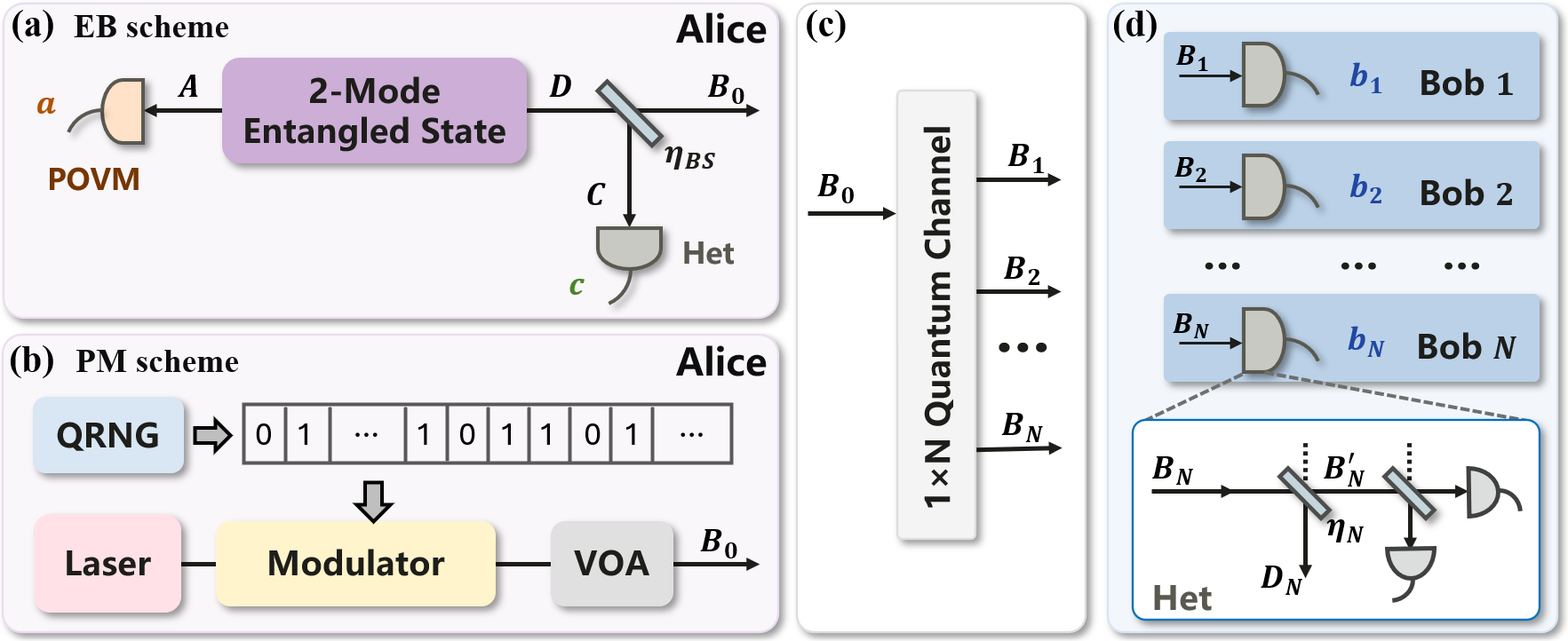}
\caption{\textbf{ Point-to-multipoint CV-QAN protocol with discrete modulation.} \textbf{(a)} Entanglement-based scheme for Alice (Server). 
A three-mode entangled source state $\rho_{ACB_0}$ is prepared, and mode $A$ is measured by positive-operator valued measurement (POVM), mode $C$ is measured by heterodyne detection (Het), mode $B_0$ is sent into the quantum channel.
\textbf{(b)} Prepare-and-measure scheme for Alice (Server). A quantum random number generator (QRNG) produces $n$-bit symbols to drive the modulator, which encodes the continuous-wave laser into one of the $2^n$ coherent states in the discrete constellation. \textbf{(c)} $1\times N$ quantum channel. 
\textbf{(d)} $N$ Bobs (Users). Bobs receive the transmitted states and perform heterodyne detection, obtaining the results $b_1, \dots, b_N$. 
}\label{Protocol}
\end{figure}

The proposed discrete-modulated CV-QAN protocol is illustrated in Fig. \ref{Protocol}. Depending on the state preparation implementation at the server, the protocol can be described by two equivalent schemes: the entanglement-based (EB) scheme and the prepare-and-measure (PM) scheme. In the EB scheme (Fig. \ref{Protocol} \textbf{(a)}), Alice prepares a two-mode entangled state $|\Psi\rangle_{AD}=\sum_{i=1}^{n}\sqrt{\nu_i}|\alpha_A^i\rangle |\theta_D^i\rangle $, where $|\alpha_A^i\rangle$ and $|\theta_D^i\rangle$ are orthogonal states that diagonalize the mixed states $\rho_A$ and $\rho_D$. Mode $D$ is split into modes $C$ and $B_0$ via a beam splitter with transmittance $\eta_{BS}$. Alice keeps modes $A$ and $C$, performing a positive-operator valued measurement (POVM) on mode $A$ with result $a$, and a heterodyne measurement on mode $C$ with result $c$. These measurements project $B_0$ onto the desired DM coherent state $\rho_{B_0}^{a,c}$. Subsequently, the state $\rho_{B_0}^{a,c}$ is transmitted via a public $1\times N$ quantum channel fully controlled by eavesdropper Eve (Fig. \ref{Protocol} \textbf{(c)}). The users (Bob 1, ..., Bob $N$) receive the states and independently perform heterodyne measurement to obtain classical results $b_i$ (for $i=1,2,\dots, N$), as shown in Fig. \ref{Protocol} \textbf{(d)}. Finally, after post-processing procedure, including parameter estimation, error correction, and privacy amplification, Alice and each Bob independently extract their secure keys.

In our EB scheme, the state sent to Bob is decided by Alice's POVM result $a$, and mode $C$ is introduced to assist the security analysis. This requires the conditional state $\rho_{CB_0}^{a}$ given $a$ to be a product state \cite{li2018user}, that is $\rho_{CB_0}^{a}=\rho_{C}^{a}\otimes\rho_{B_0}^{a}$, ensuring that mode $B_0$ is projected onto a unique conditional state independent of the subsequent measurement on mode $C$. 

Now we explain the corresponding PM scheme shown in Fig. \ref{Protocol}\textbf{(b)}. To perform the security analysis, we need to construct the $(N+2)$-mode covariance matrix $\gamma_{AC\mathbf{B}}\ (\mathbf{B}=B_1, B_2, \dots, B_N)$, in which the sub-matrix between modes $\mathbf{B}$ and $C$ is estimated from the measurement results $\mathbf{b}(=b_1, b_2, \dots, b_N)$ and $c$. The results $\mathbf{b}$ are directly available at the users' side, while $c$ equals the mean values of the quadratures for \(\rho_C\) plus a random fluctuation, which needs to be simulated using an additional quantum random number generator in the PM model. 
However, the product feature of $\rho_{CB_0}^a$ makes sure that only the mean quadrature values of $\rho_{C}$ are required, which can be easily calculated with the sending state $\rho_{B_0}$. Therefore, the PM scheme shares the same hardware structure with existing CV-QAN systems, where Alice prepares a coherent state $\rho_{B_0}$, randomly chosen from an $n$-coherent-state set \(\{\alpha_{1},\alpha_{2},\dots,\alpha_{n}\}\) with discrete probability distribution \(\{p_1,p_2,\dots,p_n\}\). Alice sends the state into the quantum channel, and the rest is the same as the EB scheme.


\begin{figure}[t]
\centering
\includegraphics[width=0.47\textwidth]{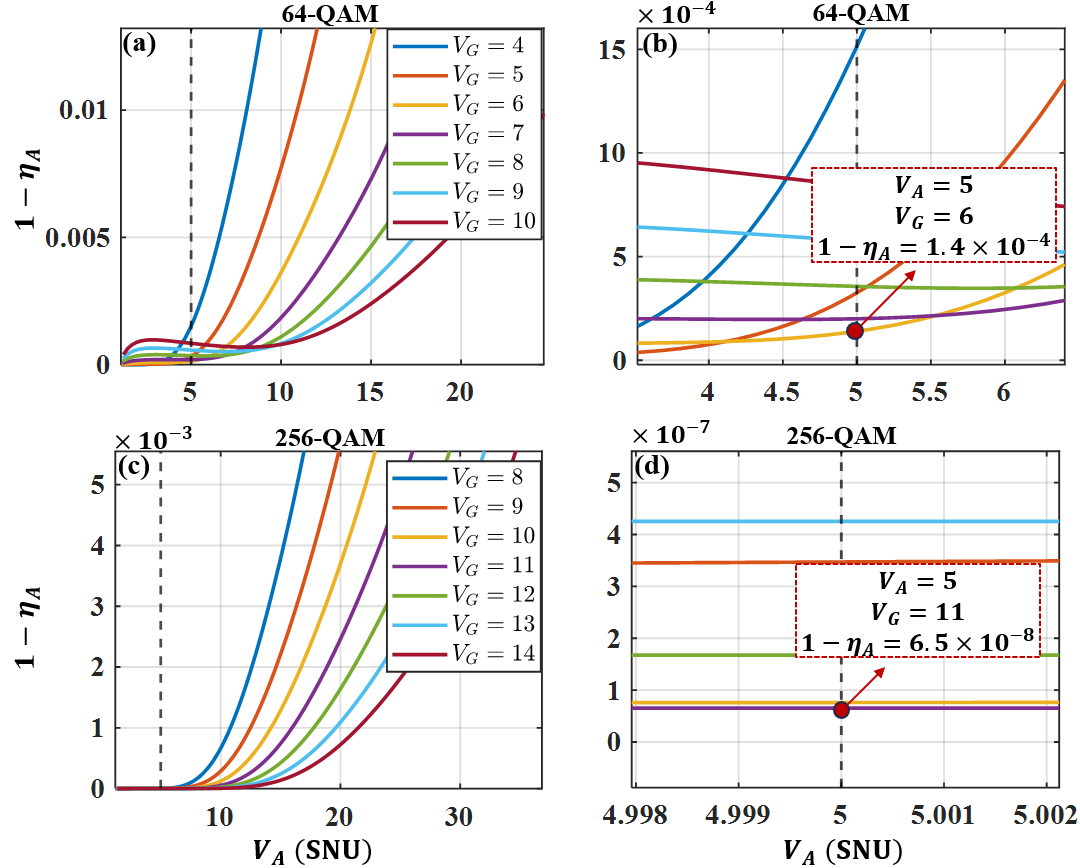}
\caption{\textbf{Constellation optimization}. Find the optimal $\eta_A$ at $V_A=5$ SNU for 64-QAM (\textbf{(a)} and \textbf{(b)}) and 256-QAM (\textbf{(c)} and \textbf{(d)}). Figures \textbf{(b)} and \textbf{(d)} are enlarged views of \textbf{(a)} and \textbf{(c)}, respectively.
}\label{SimulationSource}
\end{figure}

The above framework enables the pre-optimization of the state constellation before we run the entire protocol. 
For a standard $n$-QAM ($n=L^2$, with $L$ a positive integer) format, coherent states are placed at the intersections of \(L\) equally spaced columns and \(L\) equally spaced rows in phase space (or classically called constellation map). If the space between adjacent columns (or rows) is \(2r\), then the positions of the \(n\) coherent states can be written as
\begin{equation} 
    \{\forall \mu, \nu \in [1,L], \alpha_{\mu \nu}=(2\mu-1-L)r+i \cdot (2\nu-1-L)r\}. 
\end{equation}
For this standard QAM constellation, the covariance matrix of \(|\Psi_{AD}\rangle\) can be written as
\begin{equation} 
    \gamma_{AD}=
    \begin{bmatrix} 
            V_AI_2 & \phi_{AD}\sigma_Z \\ 
    \phi_{AD}\sigma_Z & V_DI_2 
    \end{bmatrix}, 
\end{equation}
where $I_2=
\begin{bmatrix}
		1 & 0 \\
		0 & 1
\end{bmatrix}$, $\sigma_Z=
\begin{bmatrix}
		1 & 0 \\
		0 & -1
\end{bmatrix}$. According to the uncertainty principle, we know $\phi_{AD} \le \sqrt{V_A^2-1}$, then a dimensionless parameter $\eta_A=\phi_{AD}^2/(V_A^2-1)$ is defined to  evaluate the deviation of $|\Psi_{AD}\rangle$ from a two-mode squeezed state (TMSV). The goal of the constellation optimization is to make $\eta_A$ as close to 1 as possible. Fig. \ref{SimulationSource} shows the pre-optimization of 64-QAM (\textbf{(a)} and \textbf{(b)}) and 256-QAM (\textbf{(c)} and \textbf{(d)}) constellations. We use Gaussian probabilistic constellation shaping (PCS), where the probability of the state $|\alpha_{\mu \nu}\rangle$ follows $p(|\alpha_{\mu \nu}\rangle)\propto \exp[-|\alpha_{\mu \nu}|^2/(2V_G)]$. The above definition simplifies the optimization of $\eta_A$ to only two relative parameters $V_A$ and $V_G$, and the results show that at a fixed mode variance $V_A=5$ SNU, the optimal $V_G$ is 6 for 64-QAM and 11 for 256-QAM, the corresponding values of $\eta_A$ are shown in Tab. \ref{Source}.
\begin{table}[h]
\centering
\renewcommand{\arraystretch}{1.15}
\caption{Source parameters of QAM constellations.}

\begin{tabular*}{\linewidth}{@{}@{\extracolsep{\fill}}l c c r@{}}
\toprule
\textbf{Constellation} & \(\boldsymbol{V_A}\) & \(\boldsymbol{V_G}\) & \(\boldsymbol{\eta_A}\) \\ \midrule
64-QAM  & 5 & 6 & \(1-1.4\times10^{-4}\) \\
256-QAM & 5 & 11 & \(1-6.5\times10^{-8}\) \\
\bottomrule
\end{tabular*}

\label{Source}
\end{table}

This constellation pre-optimization not only allows us to first select a state the system can prepare and then set the optimal sending probability of each state, but also separates source optimization from the subsequent security analysis. 
As a result, the computational complexity of the security analysis is decoupled from the constellation cardinality, thereby enabling an efficient security analysis for arbitrary high-order discrete modulation formats.

\subsection*{Security analysis}

The security analysis framework is based on the equivalence of the above EB and PM models. Here, we restrict our analysis to reverse reconciliation in the asymptotic limit. For collective attacks, the secret key rate between Alice and Bob $i$ is given by 
\begin{equation}
K_{AB_i}=\beta I(a:b_i)-S(b_i:E\mathbf{b_r}),
\label{eq1}
\end{equation}
where $\mathbf{b_r}$ is the classical modes of the remaining Bobs (e.g., for $i = 1, \mathbf{b_r} = b_{2,3,...,N}$). $\beta$ is the reconciliation efficiency, $I(a:b_i)$ is the Shannon mutual information between the data of 
Alice and Bob $i$, and $S(b_i:E\mathbf{b_r})$ is the maximum information available between Bob $i$ and Eve when Eve can get all the measurement information $\mathbf{b_r}$ from the other Bobs. 
With the optimality of Gaussian states, we can numerically calculate the upper bound of $S(b_i:E\mathbf{b_r})$, which can be written as \cite{bian2026approaching}
\begin{equation}
    \begin{aligned}
        S^\mathrm{G}(b_i:E\mathbf{b_r})=&I(b_i:\mathbf{b_r})+S(\rho_{ACB_i}^{\mathbf{b_r}})-S(\rho_{AC}^{b_i\mathbf{b_r}}) \\
    =& I(b_i:\mathbf{b_r})+S(b_i:E|{\mathbf{b_r}}).
    \end{aligned}
    \label{eq4}
\end{equation} 


\begin{figure}[t]
\centering
\includegraphics[width=0.4\textwidth]{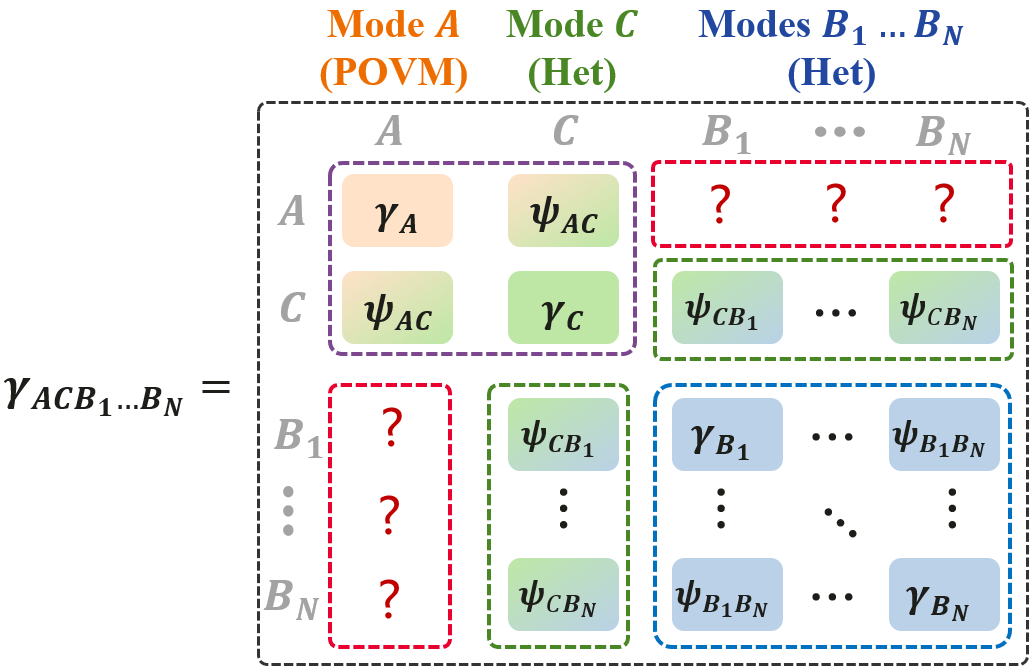}
\caption{\textbf{The covariance matrix $\gamma_{ACB_1\dots B_N}$.} The red blocks representing covariance terms between mode $A$ and each mode $B_i$ ($i=1,2,\dots,N$) are unknown.
}\label{Matrix}
\end{figure}

\begin{figure*}[t]
\centering
\includegraphics[width=\textwidth]{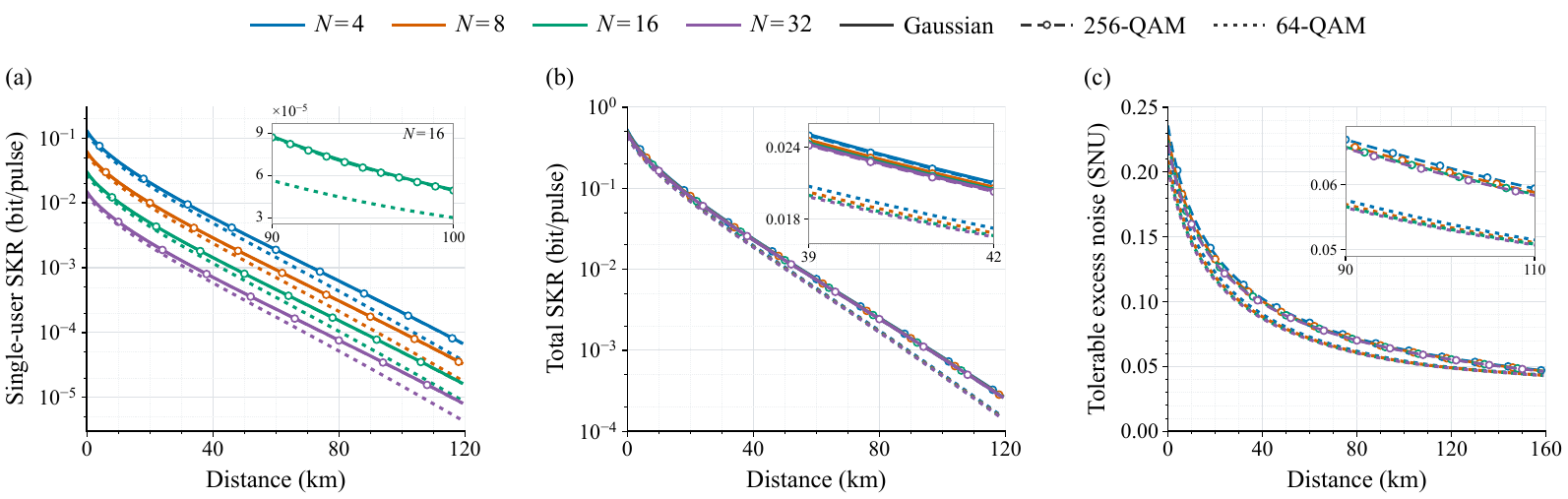}
\caption{\textbf{Simulated performance of the DM CV-QAN protocol.} (a) Single-user secret key rate $K_{AB_i}$. (b) Total key rate $K_{\mathrm{tot}}=N K_{AB_i}$ for the symmetric network. (c) Estimated maximum tolerable feeder excess noise, defined by $K_{AB_i}=0$. Colors indicate $N=4,8,16,32$; solid, dashed with open circles, and dotted curves denote Gaussian modulation, 256-QAM, and 64-QAM, respectively. Simulation parameters: Reconciliation efficiency $\beta=0.95$, modulation variance $V_M=3.6$ SNU, a detector with detection efficiency $\eta_d=0.67$, electronic noise $v_{el}=0.1$ SNU, and fiber loss $0.2$ dB/km; excess noise $\varepsilon=0.04$ SNU in (a,b).}\label{fig2}
\end{figure*}

The von Neumann entropies in Eq. \ref{eq4} can be calculated from the covariance matrix \(\gamma_{AC\mathbf{B}}\) (where $\mathbf{B}=B_1B_2\dots B_N$), which is established from the measurement results of all legitimate parties and can be expressed in the form of several sub-matrices, 
\begin{equation}
		\gamma_{AC\mathbf{B}}=
\begin{bmatrix}
\gamma_A & \psi_{AC} & \kappa_{A\mathbf{B}}\\
\psi_{AC}^T & \gamma_C & \psi_{C\mathbf{B}}\\
\kappa_{A\mathbf{B}}^T & \psi_{C\mathbf{B}}^T & \gamma_{\mathbf{B}}
\end{bmatrix}.
\end{equation}
Here, \(\gamma_A,\gamma_C\) and \(\psi_{AC}\) can be theoretically calculated from the source model and its optimized parameters, \(\psi_{CB}\) and \(\gamma_B\) can be estimated after Alice and Bob randomly share part of their coherent measurement results.
The covariance matrix construction method based on experimental data without mode $C$ is detailed in Methods.
In this matrix, since mode $A$ is measured using a POVM rather than by homodyne or heterodyne detection, the covariance terms between $A$ and each mode $B_1, B_2, \dots,B_N$ cannot be directly estimated. As a result, the correlation block $\kappa_{A\mathbf{B}}=
\begin{bmatrix}
\kappa_{AB_1} & \kappa_{AB_2} & \dots & \kappa_{AB_N}
\end{bmatrix}$
and all its sub-matrices $\kappa_{AB_i}$ are unknown, as illustrated with the red blocks in Fig. \ref{Matrix}.

In this case, $S(b_i:E|{\mathbf{b_r}})$ becomes a function of the unknown term $\kappa_{A\mathbf{B}}$ and cannot directly yield a unique solution. However, the uncertainty principle imposes constraints on the covariance matrix, that is, $\gamma_{AC\mathbf{B}}+i\Omega \ge 0$, which confines the possible values of $\kappa_{A\mathbf{B}}$ to the set $\mathcal{K}$. 
Therefore, by searching through the set $\mathcal{K}$, we can find the maximum value of $S(b_i:E|{\mathbf{b_r}})$, then the key rate can be redefined as
\begin{equation}
    K_{AB_i}=\beta I(a:b_i)-I(b_i:\mathbf{b_r}) -\sup_{\kappa_{A\mathbf{B}}\in\mathcal{K}}S_{\kappa_{A\mathbf{B}}}^G(b_i:E|{\mathbf{b_r}}),
\label{SKR}
\end{equation}
and the total key rate of the network is thus given by $K_{\mathrm{tot}}=\sum_{i=1}^N K_{AB_i}$.

Although the uncertainty principle confines the feasible values of $\kappa_{A\mathbf{B}}$ to the set $\mathcal{K}$, directly searching over this set remains computationally demanding because each sub-matrix $\kappa_{AB_i}$ contains four independent unknown parameters. To overcome this difficulty, we perform a symmetrization procedure \cite{Supplemental}, which yields a tight lower bound on the secret key rate while reducing each correlation matrix to the form $\kappa_{AB_i}^{\mathrm{sym}}=\kappa_i\sigma_Z$ with only a single free parameter. Furthermore, the feasible range of each $\kappa_{AB_i}^{\mathrm{sym}}$ can be determined from the physicality condition $\gamma_{ACB_i}+i\Omega \ge 0$, yielding the search interval $\mathcal{K}^{\mathrm{sym}}=\{\kappa_i|\kappa_i \in [\bar{\kappa}_i-R_i, \bar{\kappa}_i+R_i]\}$, where
\begin{equation}
     \bar{\kappa}_i = \sqrt{T_{cb_i}\,\eta_{A}\,(1-\eta_{BS})\,\big(V_{A}^{2}-1\big)}.
    \end{equation}
\begin{equation}
R_i = \sqrt{T_{cb_i}\,\varepsilon_{cb_i}\,(1-\eta_{A})\,(V_{A}+1)}.   
\end{equation}
The parameters \(T_{cb_i}\) and \(\varepsilon_{cb_i}\) are defined from the symmetrized two-mode sub-matrix $\gamma_{CB}^{\mathrm{sym}}$, as detailed in Methods.
Finally, Eq. \ref{SKR} can be updated as
\begin{equation} 
        K_{AB_i}=\beta I(a:b_i)-I(b_i:\mathbf{b_r}) -\sup_{\kappa_{AB}^{\mathrm{sym}} \in \mathcal{K}^{\mathrm{sym}}}S_{\kappa_{i}}^G(b_i:E|{\mathbf{b_r}}),
\end{equation}
which significantly simplifies the numerical search for the secret key rate.

\subsection*{Simulation results}

The simulated performance of our protocol is shown in Fig.~\ref{fig2}, including both 64-QAM and 256-QAM cases compared with the Gaussian-modulated scheme. In the simulation settings, we consider reverse reconciliation and a fiber loss of $0.2$ dB/km. The reconciliation efficiency is $\beta=0.95$, and the detection efficiency and electronic noise of the trusted detectors are $(\eta_d,v_{el})=(0.67,0.1)$. The optimized source parameters are listed in Table~\ref{Source}. The transmittance $\eta_{BS}$ is $0.9$, giving a modulation variance of $V_M=\eta_{BS}(V_A-1)=3.6$ SNU. In Fig.~\ref{fig2}(a) and (b), the feeder excess noise is set to $0.04$ SNU. The number of users is set to $N=4,8,16,$ and $32$.

\begin{figure*}[t]
\centering
\includegraphics[width=17 cm]{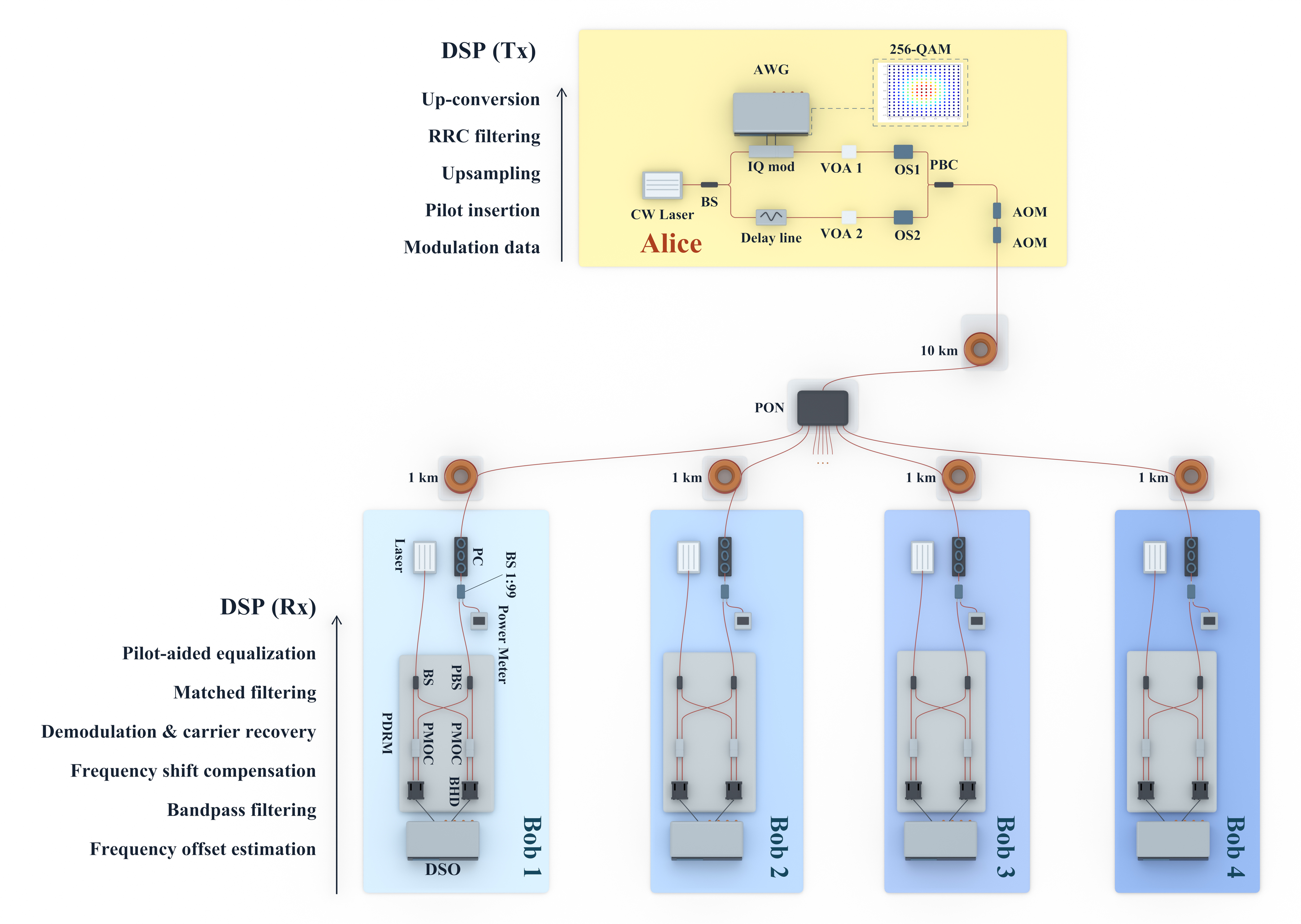}
\caption{\textbf{Experimental setup of the QAN system with discrete modulation.}  CW laser, continuous-wave laser; AWG, arbitrary waveform generator; IQ mod, in-phase/quadrature modulator; VOA, variable optical attenuator; OS, optical switch; PBC, polarization beam combiner; AOM, acousto-optic modulator; PON, passive optical network; PC, polarization controller; PDRM, polarization diversity receiver module; PBS: polarization beam splitter; BS: beam splitter; PMOC: polarization-maintaining optical couplers; DSP, digital signal processing; DSO, digital storage oscilloscope.}\label{fig_exp}
\end{figure*}

Fig.~\ref{fig2}(a) shows the single-user secret key rates for different transmission distances and user numbers. The single-user key rate decreases as the transmission distance or the number of users increases. Fig.~\ref{fig2}(b) shows the total secret key rates of the network for different user numbers. The total key rates for different $N$ are close to each other, indicating that parallel key generation largely compensates for the decrease in the single-user key rate. At $100$ km, the total key rate of the 256-QAM scheme decreases by only about $3.4\%$ when the number of users increases from $4$ to $32$.

Furthermore, the figure highlights the relative gap between the 64- and 256-QAM curves. This relative gap becomes more pronounced with transmission distance, reflecting that, as loss increases, the performance of lower-order modulation schemes degrades more rapidly relative to the Gaussian-modulated scheme, whereas higher-order modulation schemes remain closer to the Gaussian benchmark. Therefore, increasing the number of coherent states from $64$ to $256$ drives the performance closer to the Gaussian benchmark. Our results show that a constellation size of $256$ is already sufficient to exhibit near-Gaussian performance for both per-user and total network key rates under the considered simulation conditions.

Fig.~\ref{fig2}(c) illustrates the maximum tolerable excess noise for the proposed protocol. The tolerable excess noise decreases as the transmission distance increases, while the number of users has a smaller effect. At $100$ km, the estimated tolerable excess noise is approximately $0.053$--$0.054$ SNU for 64-QAM and $0.062$--$0.063$ SNU for 256-QAM when $N$ ranges from $4$ to $32$. These results show that the 256-QAM scheme can tolerate higher excess noise than the 64-QAM scheme for the considered network sizes. The estimated noise thresholds remain above the $0.04$ SNU used in the key-rate simulations, supporting operation over access-network distances under the assumed noise conditions. The combination of near-Gaussian key-rate performance and noise tolerance provides a foundation for constructing high-rate quantum access networks.

\begin{figure*}[t]
\centering
\includegraphics[width=0.88\textwidth]{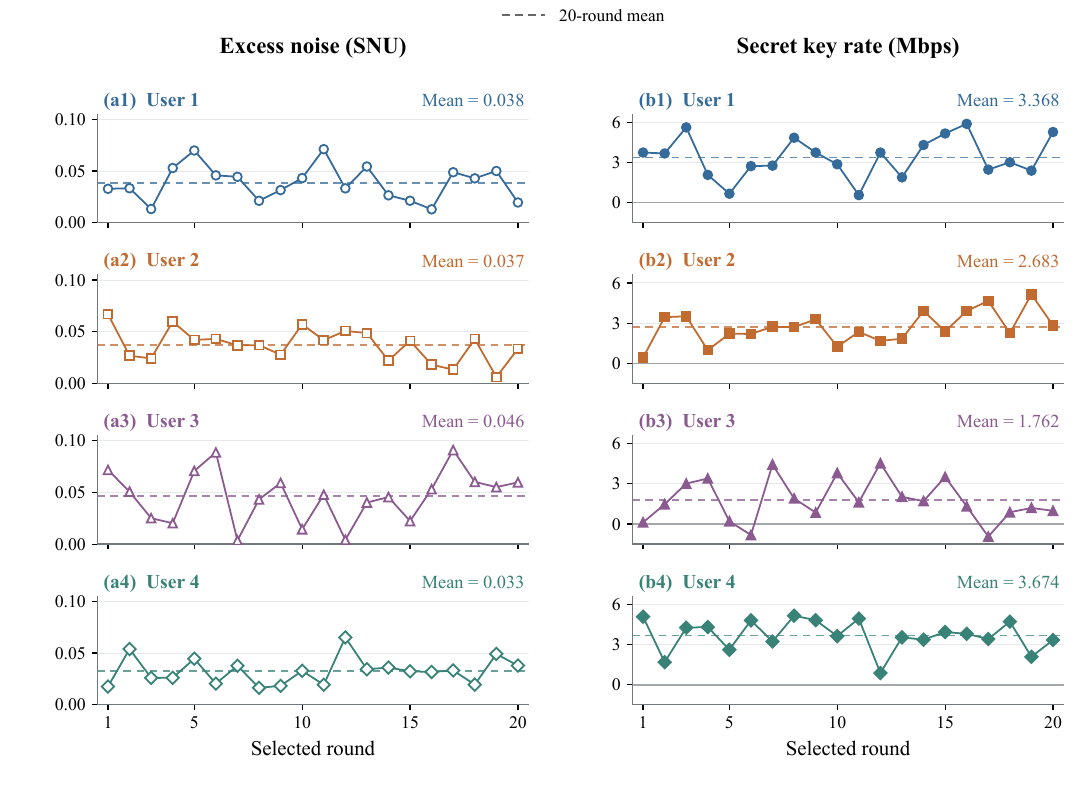}
\caption{\textbf{Experimental excess noise and calculated secret key rates for four users in the 16-node 256-QAM QAN over 11 km.} (a1)--(a4) Estimated excess noise (open markers) and (b1)--(b4) calculated secret key rates (filled markers) over 20 selected rounds, with $2.56 \times 10^8$ symbols per round. Colors and marker shapes identify the same user across both columns. Dashed lines indicate the 20-round means, labeled above each panel. Gray horizontal lines in (b1)--(b4) mark zero key rate.}\label{fig_EN}
\end{figure*}

\subsection*{Experimental setup}

The experimental architecture of the $1\times N$ DM CV-QKD access network is depicted in Fig. \ref{fig_exp}, comprising a central quantum network server (Alice), a passive optical network (PON) infrastructure, and multiple distributed quantum network users (Bobs). To evaluate network scalability, the capacity N is reconfigured to 16, 8, and 4. In each configuration, four physical receiver nodes are characterized to perform security analysis, effectively simulating trusted-node ratios of $25\%$, $50\%$, and $100\%$, respectively. At the transmitter side, an ultra-low linewidth ($< 100$ Hz) continuous-wave (CW) fiber laser, operating at 1550.12 nm with a launch power of 13 dBm, serves as the primary optical carrier. The output is bifurcated via a beam splitter (BS) into a signal branch and a reference branch. The signal branch is modulated with high-order QAM (64QAM or 256QAM) formats using a 23 GHz In-phase/Quadrature (IQ) modulator. To drive the modulator, a 30 GSa/s arbitrary waveform generator (AWG) synthesizes the quadrature components (x and p) with a 1 GHz frequency shift. Here, the IQ modulator is biased at the optical single-sideband suppressed-carrier (OSSB-SC) point via an automatic bias controller to maintain high signal purity. The quantum signals are pulse-shaped using a digital root-raised cosine (RRC) filter (roll-off factor 0.1) at a symbol rate of 1.5 GBaud. Time-interleaved QPSK pilot symbols, with amplitudes three times those of the quantum signals, are multiplexed to facilitate compensation of channel impairments. Notably, no electronic amplification is employed in the modulation path to eliminate excess noise. Precise control of the modulation variance and reference power is achieved through independent variable optical attenuators (VOA). The quantum and reference signals are subsequently combined via a polarization beam combiner (PBC), achieving hybrid multiplexing in both polarization and frequency domains to minimize cross-talk. Real-time shot-noise unit (SNU) calibration is ensured by two cascaded acousto-optic modulators (AOM) configuration, providing a high extinction ratio ($> 100$ dB) to suppress the signal power to the vacuum level. The PON consists of an 11 km standard single-mode fiber (SSMF) followed by a $1\times N$ optical power splitter. At the user end, four independent coherent receivers simulate heterogeneous network nodes. Each Bob utilizes an autonomous local oscillator (LO) laser with a linewidth below 100 Hz and a frequency offset of approximately 1.9 GHz relative to Alice's carrier. After polarization optimization via a polarization controller (PC), the incoming signal is processed by a polarization diversity receiver module (PDRM). The PDRM, comprising a PBS, a BS, and balanced homodyne detectors (BHDs), enables the simultaneous and isolated detection of quantum and reference signals, effectively mitigating the leakage of the high-power reference signal into the quantum channel. The BHDs feature a 1.6 GHz bandwidth and a responsivity of 0.95 A/W. To streamline the network-wide calibration, we adopt a unified SNU calibration strategy where the shot noise unit is defined by the aggregate variance of shot and electronic noise. Finally, the heterodyne signals are digitized at 8 GSa/s and processed offline for high-fidelity raw data demodulation.
Here, the offline digital signal processing (DSP) comprises frequency offset estimation, bandpass filtering, frequency shift compensation, demodulation and carrier recovery, matched filtering, and pilot-aided equalization. Detailed descriptions of the DSP architectures are provided in the Methods section.

\begin{table}[ht]
  \centering
\renewcommand{\arraystretch}{1.15}
  \caption{Experimental parameters for the 16-node QAN system with 256-QAM modulation.}
  \label{ExpPar}
  \small

  \begin{tabular*}{\linewidth}{@{}@{\extracolsep{\fill}}l r@{}}
\toprule
    \textbf{Parameter} & \textbf{Value} \\ \midrule
    Modulation variance & 3.6 SNU \\
    Repetition frequency & 1.5 GHz \\
    Training sequence ratio & $1/8$ \\
    Channel transmittance &
      \begin{tabular}[t]{@{}l@{}}
        $T_{\mathrm{Bob1}}=0.020$;
         $T_{\mathrm{Bob2}}=0.014$\\
        $T_{\mathrm{Bob3}}=0.014$;
         $T_{\mathrm{Bob4}}=0.017$
      \end{tabular} \\
    Detection efficiency &
      \begin{tabular}[t]{@{}l@{}}
        $\eta_{\mathrm{Bob1}}=0.6336$;
         $\eta_{\mathrm{Bob2}}=0.7125$\\
        $\eta_{\mathrm{Bob3}}=0.6252$;
         $\eta_{\mathrm{Bob4}}=0.7012$
      \end{tabular} \\
    Reconciliation efficiency & 95\% \\
  \bottomrule
\end{tabular*}

\end{table}

\begin{figure}[t]
\centering
\includegraphics[width=0.9\linewidth]{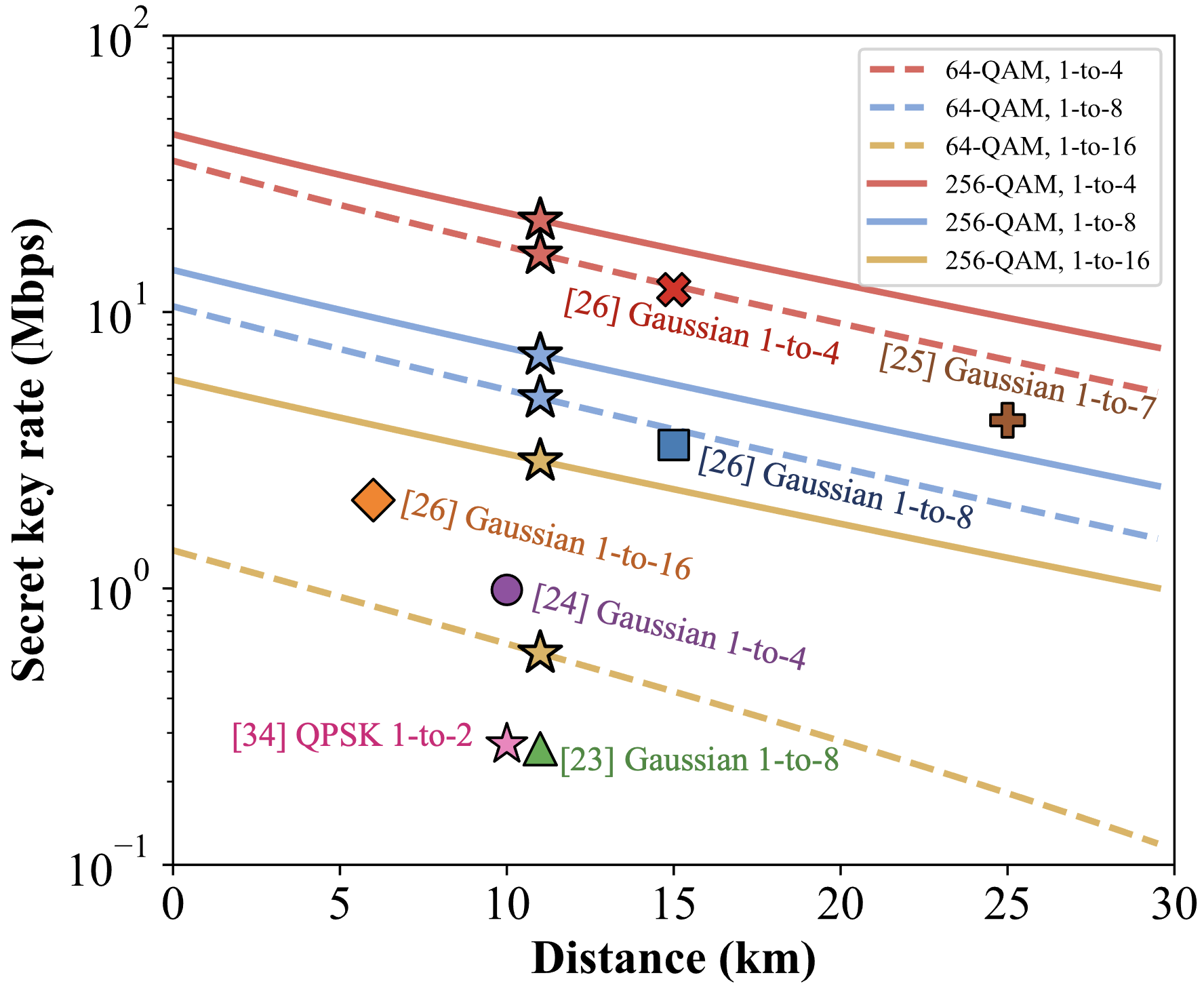}
\caption{\textbf{Experimental key rates and numerical simulations.} The five pointed stars correspond to the experimental results at 11 km with 1-to-4, 1-to-8, and 1-to-16 network configurations and four trusted users. The solid lines and dashed lines are the numerical simulations of single-user secret key rates in 256-QAM and 64-QAM networks, respectively, using experimental parameters. 
For comparison, we show the key rates of the previous QANs with Gaussian modulation \cite{hajomer2024passive, qi2024experimental, xu2025ofdm, pan2025high} and discrete modulation \cite{kanitschar2024composable}.}\label{fig_expRes}
\end{figure}

\begin{table*}[t]
  \centering
  \caption{Comparison of different quantum access networks.}
  \label{ComExpResults}
  \small
  \setlength{\tabcolsep}{3pt}
  \renewcommand{\arraystretch}{1.12}
  \begin{tabular*}{\linewidth}{@{}@{\extracolsep{\fill}}l c c c c c c c r@{}}
    \toprule
    \textbf{Literature} & \shortstack{\textbf{Repetition}\\\textbf{frequency}} & \textbf{Modulation} & \shortstack{\textbf{Measured}\\\textbf{users, $m$}} & \shortstack{\textbf{Network}\\\textbf{capacity, $N$}} & \shortstack{\textbf{Feeder}\\\textbf{fiber (km)}} & \shortstack{\textbf{Drop}\\\textbf{fiber (km)}} & \shortstack{\textbf{SKR}\\\textbf{(Mbps)}} & \textbf{Year} \\
    \midrule
    \cite{hajomer2024passive} & 100 MHz & Gaussian & 8 & 8 & 10 & 1 & 0.263 & 2024 \\
    \cite{qi2024experimental} & 100 MHz & Gaussian & 4 & 4 & 10 & / & 0.988 & 2024 \\
    \cite{xu2025ofdm} & 500 MHz & Gaussian & 7 & 8 & 25 & / & 4.06 & 2025 \\
    \cite{pan2025high} & 1 GHz & Gaussian & 4 & 4 & 10 & 5 & 12.050 & 2025 \\
      & & & 4 & 8 & 10 & 5 & 3.303 & \\
      & & & 4 & 16 & 5 & 1 & 2.087 & \\ \addlinespace[4pt]
    \cite{kanitschar2024composable} & 125 MBaud & QPSK & 2 & 2 & / & 10 & 0.273 & 2024 \\ \addlinespace[4pt]
    This work & 1.5 GBaud & 64-QAM & 4 & 4 & 10 & 1 & 16.171 & 2026 \\
      & & & 4 & 8 & 10 & 1 & 4.882 & \\
      & & & 4 & 16 & 10 & 1 & 0.517 & \\ \addlinespace[4pt]
      & & 256-QAM & 4 & 4 & 10 & 1 & 21.480 & \\
      & & & 4 & 8 & 10 & 1 & 6.957 & \\
      & & & 4 & 16 & 10 & 1 & 2.872 & \\
    \bottomrule
  \end{tabular*}
\end{table*}

\subsection*{Experimental results}

We present the experimental results for both 64-QAM and 256-QAM modulation formats, where the 256-QAM system exhibits significantly improved performance compared with the 64-QAM scheme. Tab. \ref{ExpPar} summarizes the key parameters of the 16-node 256-QAM QAN system. The modulation variance is set to 3.6 SNU to balance the signal-to-noise ratio and reconciliation efficiency. The signal repetition frequency is 1.5 GBaud, and the training-sequence ratio is $1/8$, resulting in an effective repetition frequency of 1.3125 GBaud. The reconciliation efficiency is $95\%$. The detection efficiencies of the four receivers are \(\eta_{\mathrm{Bob1}}=0.6336,\;\eta_{\mathrm{Bob2}}=0.7125,\;\eta_{\mathrm{Bob3}}=0.6252,\;\eta_{\mathrm{Bob4}}=0.7012\). The corresponding channel transmittances for the four users are \(T_{\mathrm{Bob1}}=0.020,\;T_{\mathrm{Bob2}}=0.014,\;T_{\mathrm{Bob3}}=0.014,\;T_{\mathrm{Bob4}}=0.017\). The excess noise and secret key rate for each test round are estimated using 40 frames of data. Each frame contains $6.4\times 10^6$ symbols, so the total number of symbols used for parameter estimation is $2.56\times 10^8$.


Figure \ref{fig_EN} presents the estimated excess noise and calculated secret key rate over 20 selected rounds, with the mean values labeled above the corresponding panels. As shown in Fig. \ref{fig_EN} (a1)-(a4), the excess noise of all users remains relatively stable with small fluctuations throughout the experiment. The average excess noise values of the four users are 0.038, 0.037, 0.046, and 0.033 SNU, respectively. In addition, Users 1, 2, and 4 exhibit relatively small fluctuations, while User 3 shows more noticeable variations across different rounds, mainly because its relatively higher channel loss and lower detection efficiency make the secret key rate more sensitive to parameter fluctuations. Figure \ref{fig_EN} (b1)-(b4) shows the corresponding calculated secret key rates. The average calculated secret key rates of the four users are 3.368, 2.683, 1.762, and 3.674 Mbps, respectively. All four users have positive mean calculated key rates over the selected rounds, although User 3 exhibits negative calculated values in two rounds.

The estimated average secret key rate of the investigated QAN system is presented in Fig. \ref{fig_expRes} and compared with previous works. For the 256-QAM scheme, the 4-node network achieves an average per-user secret key rate of 21.480 Mbps at 11 km, demonstrating the highest performance among existing approaches. Additionally, the key rates for 8-node and 16-node networks are 6.957 and 2.872 Mbps, respectively, while the 64-QAM scheme yields slightly lower results, achieving 16.171 Mbps for 4-node configuration, 4.882 Mbps for 8-node and 0.517 Mbps for 16-node network.
The comparison results are summarized in Tab.
\ref{ComExpResults}. Compared with the QPSK-modulated results in Ref. \cite{kanitschar2024composable}, our scheme achieves roughly two orders of magnitude higher key rates under comparable link conditions while supporting larger user capacity. Compared with the Gaussian-modulated system in Ref. \cite{pan2025high}, the proposed scheme also demonstrates competitive performance benefiting from the higher system repetition frequency.

\section*{Discussion}


As QKD evolves from point-to-point links toward ultrahigh-speed, large-scale, and metropolitan network deployments, QANs are expected to play a pivotal role as the “last mile” of future quantum communication infrastructures. Realizing practical QANs requires simultaneously achieving high scalability, low implementation cost, and compatibility with existing optical fiber communication infrastructure. In this work, we present a DM CV-QAN framework that addresses the security-analysis challenges associated with high-order modulation formats. By reformulating the security constraints into a single uncertainty-principle-based condition, the computational complexity of the security proof becomes independent of constellation cardinality, enabling practical and provably secure implementations with large modulation alphabets. Based on this framework, we experimentally demonstrate a 1.5-GBaud discrete-modulated CV-QAN system employing 256-QAM over an 11-km access link. The proposed protocol achieves an average per-user asymptotic secret key rate of 2.872 Mbps in a 16-node network configuration. Furthermore, the obtained key rates approach those of Gaussian-modulated protocols while maintaining significantly lower implementation complexity and hardware cost.

In summary, we have theoretically established and experimentally validated a high-speed DM CV-QAN architecture that combines strong performance, scalability, and practical deployability. These results highlight the potential of high-order discrete modulation as a promising route toward cost-effective and high-capacity QANs. Nevertheless, several important challenges remain. The computational cost of secret key rate evaluation still increases with the number of users, motivating future efforts toward more efficient security-analysis methods and tighter key-rate bounds. In addition, finite-size effects and composable security remain to be fully investigated. Addressing these issues will further strengthen the theoretical foundations and practical applicability of next-generation QANs.

\section*{Methods}

\subsection*{Covariance matrix construction based on experimental data}

The covariance matrix we need to construct is
\begin{equation}
		\gamma_{AC\mathbf{B}}=
\begin{bmatrix}
\gamma_A & \psi_{AC} & \kappa_{A\mathbf{B}}\\
\psi_{AC}^T & \gamma_C & \psi_{C\mathbf{B}}\\
\kappa_{A\mathbf{B}}^T & \psi_{C\mathbf{B}}^T & \gamma_{\mathbf{B}}
\end{bmatrix},
\end{equation}
where the sub-matrix $\gamma_{AC}$ consisting of  $\gamma_A$, $\gamma_C$ and $\psi_{AC}$ can be theoretically calculated based on the source model. 
$\psi_{C\mathbf{B}}$ and $\gamma_{\mathbf{B}}$ can be estimated using measurement data. Only $\kappa_{A\mathbf{B}}$ is unknown due to the POVM measurement. Here we first explain how to calculate each term.

First, $\gamma_{AC}$ has the standard form 
\begin{equation}
\gamma_{AC}=\begin{bmatrix}
V_A I_2 & \phi_{AC} \sigma_Z \\
\phi_{AC}\sigma_Z & V_C I_2
\end{bmatrix},
\end{equation}
where $I_2=\begin{bmatrix}
1 & 0 \\
0 & 1
\end{bmatrix}$, and $\sigma_Z=\begin{bmatrix}
1 & 0 \\
0 & -1
\end{bmatrix}$.
Suppose we prepare the transmission data $(\hat{x}_{B_0}, \hat{p}_{B_0})$ with modulation variance $V_M$, additionally based on the source beam-splitting model, we have 
\begin{equation}
\begin{aligned}
    V_A&=\frac{V_M}{\eta_{BS}}+1, \\
    V_C&=(1-\eta_{BS})(V_A-1)+1, \\
    \phi_{AC}&=\sqrt{(1-\eta_{BS})\eta_A(V_A^2-1)},
\end{aligned}
\end{equation}
where $\eta_A$ is a coefficient related to the ideality of the two-mode entangled state $|\Psi_{AD}\rangle$ \cite{li2018user}.

Next, we estimate $\gamma_{\mathbf{B}}$ using Bobs' data. Suppose the measurement results at the receivers are normalized by shot-noise unit and yield $\mathbf{\hat{r}}=(\hat{x}_{B_1}, \hat{p}_{B_1}, \dots, \hat{x}_{B_N}, \hat{p}_{B_N})$, then the elements of the $2N \times 2N$ matrix $\gamma_{\mathbf{B}}$ are given by
\begin{equation}
	\gamma_{ij}:=\tfrac{1}{2}\langle\{ \Delta \hat{r}_i,\ \Delta \hat{r}_j\}\rangle,
\end{equation}
where $\Delta \hat{r}_i=\hat{r}_i-\langle \hat{r}_i \rangle$, $\langle \hat{r}_i \rangle=\mathrm{Tr}(\hat{r}_i\hat{\rho})$, and $i, j=1,2,\dots, 2N$.

Finally, we introduce how to calculate $\psi_{C\mathbf{B}}$. In our source model, under the linear transformation of the beam splitter, we can express the relationship between mode $C$ and $B_0$ as
\begin{equation}
	C=\sqrt{\frac{1-\eta_{BS}}{\eta_{BS}}}B_0-\sqrt{\frac{1}{\eta_{BS}}}U.
\end{equation}
where $U$ represents the vacuum state introduced by the beam splitter. So the $x$ and $p$ quadrature corresponds to mode $C$ can be written as
\begin{equation}
	(\hat{x}_{C}, \hat{p}_{C})=\sqrt{\frac{1-\eta_{BS}}{\eta_{BS}}}(\hat{x}_{B_0}, \hat{p}_{B_0})-\sqrt{\frac{1}{\eta_{BS}}}(\hat{x}_{U}, \hat{p}_{U}).
\end{equation}
Take the $x$-quadrature as an example, the covariance between mode $C$ and $B_i$ is
\begin{equation}
	\langle \Delta \hat{x}_C,\ \Delta \hat{x}_{B_i} \rangle=\sqrt{\frac{1-\eta_{BS}}{\eta_{BS}}}\langle \Delta \hat{x}_{B_0},\ \Delta \hat{x}_{B_i} \rangle.
\end{equation}
It can be seen that since the vacuum mode $U$ is completely independent of $B_i$, it does not affect the calculation of covariance, so the $x$ and $p$ quadrature of mode $C$ can be simplified as 
\begin{equation}
	(\hat{x}_{C}, \hat{p}_{C})=\sqrt{\frac{1-\eta_{BS}}{\eta_{BS}}}(\hat{x}_{B_0}, \hat{p}_{B_0}),
\end{equation}
which requires only the data from mode $B_0$. Therefore, we can calculate the sub-matrix $\psi_{C\mathbf{B}}$ without practically simulating the measurement results of mode $C$.

\subsection*{Numerical search methods}

The possible values of $\kappa_{A\mathbf{B}}$ are limited to the set $\mathcal{K}$ by the uncertainty principle, 
and we need to search within this set to find the $\kappa_{A\mathbf{B}}^{\mathrm{worst}}$ that maximizes Eve's information.
Generally, in $\kappa_{A\mathbf{B}}=
\begin{bmatrix}
\kappa_{AB_1} & \kappa_{AB_2} & \dots & \kappa_{AB_N}
\end{bmatrix}$, each sub-matrix $\kappa_{AB_i}=\begin{bmatrix}
\kappa_{11}^{(i)} & \kappa_{12}^{(i)} \\
\kappa_{21}^{(i)} & \kappa_{22}^{(i)}
\end{bmatrix}$ contains four unknowns, making the search process extremely complex. 
However, it has been proven that Alice and each Bob can safely perform parameter estimation using a symmetric matrix $\gamma_{AC\mathbf{B}}^{\mathrm{sym}}$ without increasing the secret key rate \cite{Supplemental}, 
\begin{equation}
		\gamma_{AC\mathbf{B}}^{\mathrm{sym}}=
\begin{bmatrix}
V_AI_2 & \phi_{AC}\sigma_Z & \kappa_{A\mathbf{B}}^{\mathrm{sym}}\\
\phi_{AC}\sigma_Z & V_CI_2 & \psi_{C\mathbf{B}}^{\mathrm{sym}}\\
(\kappa_{A\mathbf{B}}^{\mathrm{sym}})^T & (\psi_{C\mathbf{B}}^{\mathrm{sym}})^T & \gamma_{\mathbf{B}}^{\mathrm{sym}}
\end{bmatrix},
\end{equation}
where $\kappa_{A\mathbf{B}}^{\mathrm{sym}}=
\begin{bmatrix}
\kappa_{AB_1}^{\mathrm{sym}} & \dots & \kappa_{AB_N}^{\mathrm{sym}}
\end{bmatrix}$, and $\kappa_{AB_i}^{\mathrm{sym}}=\kappa_i \sigma_Z$ containing only one free parameter. 
This symmetric matrix is primarily achieved through a mixture procedure, using the convexity of SKR: the SKR for a mixture of two quantum states with equal SKR is no greater than that of the original independent states, defined as
\begin{equation} 
    K\big(\sum_{i=1}^2 p_i \rho_i\big) \le \sum_{i=1}^2 p_iK(\rho_i)=K(\rho_i),
\end{equation} 
where $\sum_i p_i=1$.

Therefore, what we now need to solve for is $\kappa_{A\mathbf{B}}^{\mathrm{sym}}$, whose range is expressed as
\begin{equation}
\mathcal{K}^{\mathrm{sym}}=\{\kappa_{A\mathbf{B}}^{\mathrm{sym}}|\Gamma^{\mathrm{sym}}=\gamma_{AC\mathbf{B}}^{\mathrm{sym}}(\kappa_{A\mathbf{B}}^{\mathrm{sym}})+i\Omega \ge 0 \},
\end{equation}
where $\Omega=\bigoplus_{k=1}^{N+2}\begin{pmatrix}0 & 1\\[4pt]-1 & 0\end{pmatrix}$.
The condition $\Gamma^{\mathrm{sym}} \ge 0$ is equivalent to all principal minors of $\Gamma^{\mathrm{sym}}$ being non-negative. Therefore, the sub-matrix $\Gamma_i^{\mathrm{sym}} = \gamma_{ACB_i}^{\mathrm{sym}} + i\Omega$ also satisfies $\Gamma_i^{\mathrm{sym}} \ge 0$ (where $\gamma_{ACB_i}^{\mathrm{sym}}$ is the $6\times 6$ matrix formed by mode $A$, $C$, and $B_i$). This sub-matrix contains only one unknown parameter \(\kappa_{i}\), thus we can transform the problem into solving the corresponding $\kappa_i$ in each $\Gamma_i^{\mathrm{sym}}$. This provides a rough search range for $\kappa_i$ and it is sufficient for computing the secret key rate. We point out that using higher-order principal minors can make the bound tighter but also increases computational complexity. 

For \(\Gamma_i^{\mathrm{sym}} \geq 0\), we can get that the range of $\kappa_i$ is a linear interval, which is $\kappa_i \in [\bar{\kappa}_i-R_i, \bar{\kappa}_i+R_i]$, where
\begin{equation}
     \bar{\kappa}_i = \sqrt{T_{cb_i}\,\eta_{A}\,(1-\eta_{BS})\,\big(V_{A}^{2}-1\big)}.
    \end{equation}
\begin{equation}
R_i = \sqrt{T_{cb_i}\,\varepsilon_{cb_i}\,(1-\eta_{A})\,(V_{A}+1)}.   
\end{equation}
The parameters \(T_{cb_i}\) and \(\varepsilon_{cb_i}\) are defined from the symmetrized two-mode covariance matrix \(\gamma_{CB_i}^{\mathrm{sym}}\) of modes \(B\) and \(C\), which has the form
\begin{equation}
\gamma_{CB_i}^{\mathrm{sym}} = \begin{pmatrix} V_{C}\,I_{2} & \phi_{CB_i}\,I_{2} \\ \phi_{CB_i}\,I_{2} & V_{B_i}\,I_{2} \end{pmatrix},
\end{equation}
Furthermore, we define \(T_{cb_i}\) and \(\varepsilon_{cb_i}\) as follows:
\begin{equation}T_{cb_i} = \frac{\phi_{CB_i}^{2}}{(V_{C}-1)^{2}},\ \ \varepsilon_{cb_i} = \frac{V_{B_i}-1}{T_{cb_i}} - (V_{C}-1).
\end{equation}

While this method sacrifices a small amount of the key rate, faster and more efficient search techniques remain an open problem for future work.

\subsection*{Secret key rate calculation based on covariance matrix}

According to the above search techniques, the calculation of the secret key rate ultimately relies on the symmetric covariance matrix \(\gamma_{AC\mathbf{B}}^{\mathrm{sym}}\); therefore, Eq. \ref{SKR} can be updated to
\begin{equation}
    \begin{aligned}
      K_{AB_i}=&\beta I(a:b_i)-I(b_i:\mathbf{b_r}) \\
      -& \sup_{\kappa_{A\mathbf{B}}^{\mathrm{sym}}\in\mathcal{K}^{\mathrm{sym}}}S_{\kappa_{A\mathbf{B}}^{\mathrm{sym}}}(b_i:E|\mathbf{b_r}).
    \end{aligned}
\label{eq26}
\end{equation}
Here, reconciliation efficiency $\beta$ is determined by error correction codes and the signal-to-noise ratio of the measurement results. The classical mutual information \(I(a:b_i)\) and $I(b_i:\mathbf{b_r})$ can be achieved with the matrix $\gamma_{AC\mathbf{B}}^{\mathrm{sym}}$, where
\begin{equation}
\begin{aligned}
I(a:b_i)
=& \tfrac{1}{2}\log_2 V_{B_{ix}} - \tfrac{1}{2}\log_2 V_{B_{ix}|A_x}\\
  +& \tfrac{1}{2}\log_2 V_{B_{ip}} - \tfrac{1}{2}\log_2 V_{B_{ip}|A_p},
\label{I_ab}
\end{aligned}
\end{equation}
and
\begin{equation}
\begin{aligned}
I(b_i:\mathbf{b_r})
=& \tfrac{1}{2}\log_2 V_{B_{ix}} - \tfrac{1}{2}\log_2 V_{B_{ix}|B_{rx}}\\
  +& \tfrac{1}{2}\log_2 V_{B_{ip}} - \tfrac{1}{2}\log_2 V_{B_{ip}|B_{rp}}.
\label{I_bb}
\end{aligned}
\end{equation}
Here, the conditional variance $V_{B_{ix}|B_{rx}}$ can be achieved from the covariance matrix $\gamma_{B_{ix}B_{rx}}$, which is composed of the x-quadrature measurement results from the current Bob and the remaining Bobs
\begin{equation}
\gamma_{B_{ix}\mathbf{B}_{rx}}=
\begin{bmatrix}
V_{B_{ix}} & \sigma \\
\sigma^{T} & \gamma_{\mathbf{B}_{rx}}
\end{bmatrix},
\end{equation}
and $V_{B_{ix}|B_{rx}}=V_{B_{ix}}-\sigma\gamma_{\mathbf{B}_{rx}}^{-1}\sigma^{T}$.
The conditional variance for the p-quadrature \(p\), \(V_{B_{ip}|\mathbf{B}_{rp}}\), is obtained analogously.

For $S_{\kappa_{A\mathbf{B}}^{\mathrm{sym}}}(b_i:E|\mathbf{b_r})$, it is written as
\begin{equation}
S_{\kappa_{A\mathbf{B}}^{\mathrm{sym}}}(b_i:E|\mathbf{b_r})
= S_{\kappa_{A\mathbf{B}}^{\mathrm{sym}}}(\rho_{ACB_i}^{\mathbf{b_r}}) - S_{\kappa_{A\mathbf{B}}^{\mathrm{sym}}}(\rho_{AC}^{b_i\mathbf{b_r}}).
\label{SbbE}
\end{equation}
Here, $S_{\kappa_{A\mathbf{B}}^{\mathrm{sym}}}(\rho_{ACB_i}^{\mathbf{b_r}})$ and $S_{\kappa_{A\mathbf{B}}^{\mathrm{sym}}}(\rho_{AC}^{b_i\mathbf{b_r}})$ can be obtained from the symplectic eigenvalues of $\gamma_{ACB_i}^{\mathbf{b_r}}$ and $\gamma_{AC}^{b_i\mathbf{b_r}}$, which can be obtained from the covariance matrix $\gamma_{AC\mathbf{B}}^{\mathrm{sym}}$ following the method in \cite{fossier2009improvement}. Finally, we can search within the range of $\kappa_{A\mathbf{B}}^{\mathrm{sym}}$ we have determined to find the minimum key rate.

\subsection*{Digital signal processing}

The receiver-side digital signal processing (DSP) comprises the following steps: 1) Frequency offset estimation. The exact center frequencies of the quantum and reference signals are initially unknown because of the frequency difference between Alice's and Bob's lasers and their frequency drift. These center frequencies are therefore estimated in the frequency domain. 2) Bandpass filtering. Frequency-domain bandpass filters with bandwidths of 1.65 GHz and 200 kHz are applied to the quantum and reference signals, respectively. 3) Frequency shift compensation. The reference signal is digitally shifted by 1 GHz to eliminate the nominal frequency separation between the quantum and reference signals. 4) Demodulation and carrier recovery. The $X$ and $P$ quadratures of the quantum states are digitally recovered from the intermediate-frequency signal. The strong reference signal is used to estimate and compensate for the frequency offset and phase noise between Alice's and Bob's lasers. 5) Matched filtering. A root-raised-cosine (RRC) filter with a roll-off factor of 0.1 is applied to the baseband quantum signal. 6) Pilot symbol aided equalization. A real-valued finite-impulse-response (FIR) equalizer is trained using the least-mean-square (LMS) algorithm and a training sequence enhanced through time-domain superposition. The equalizer compensates for imbalance between the $X$ and $P$ quadratures introduced primarily during quantum-state preparation and transmission, while mitigating residual polarization effects, intersymbol interference, and phase noise. Denoting the received training symbols by $\mathrm{TS}_{\mathrm{in}x}^{X}$, $\mathrm{TS}_{\mathrm{in}p}^{X}$, $\mathrm{TS}_{\mathrm{in}x}^{Y}$, and $\mathrm{TS}_{\mathrm{in}p}^{Y}$, the training process can be described by
\begin{equation}
\begin{aligned}
\mathrm{TS}_{\mathrm{out}x}^{X}
&=\omega_{11}\mathrm{TS}_{\mathrm{in}x}^{X}
 +\omega_{12}\mathrm{TS}_{\mathrm{in}p}^{X}+\omega_{13}\mathrm{TS}_{\mathrm{in}x}^{Y}
 +\omega_{14}\mathrm{TS}_{\mathrm{in}p}^{Y},\\
\mathrm{TS}_{\mathrm{out}p}^{X}
&=\omega_{21}\mathrm{TS}_{\mathrm{in}x}^{X}
 +\omega_{22}\mathrm{TS}_{\mathrm{in}p}^{X}+\omega_{23}\mathrm{TS}_{\mathrm{in}x}^{Y}
 +\omega_{24}\mathrm{TS}_{\mathrm{in}p}^{Y}.
\end{aligned}
\label{eq:dsp_training}
\end{equation}
The tap coefficients $\omega_{1j}$ and $\omega_{2j}$ ($j\in\{1,2,3,4\}$) are updated according to
\begin{equation}
\begin{aligned}
\omega_{1j}(n+1)&=\omega_{1j}(n)
 +\mu\varepsilon_x^{X}(n)\mathrm{TS}_{\mathrm{out}x}^{X},\\
\omega_{2j}(n+1)&=\omega_{2j}(n)
 +\mu\varepsilon_p^{X}(n)\mathrm{TS}_{\mathrm{out}p}^{X},
\end{aligned}
\label{eq:dsp_tap_update}
\end{equation}
where $\mu$ is the step size, and $\varepsilon_x^{X}(n)$ and $\varepsilon_p^{X}(n)$ are the error values, calculated as
\begin{equation}
\begin{aligned}
\varepsilon_x^{X}&=\mathrm{TS}_{x}^{X}-\mathrm{TS}_{\mathrm{out}x}^{X},\\
\varepsilon_p^{X}&=\mathrm{TS}_{p}^{X}-\mathrm{TS}_{\mathrm{out}p}^{X},
\end{aligned}
\label{eq:dsp_error}
\end{equation}
where $\mathrm{TS}_{x}^{X}$ and $\mathrm{TS}_{p}^{X}$ are the transmitted training symbols. The time-domain superposition algorithm enhances the signal-to-noise ratio (SNR) of the deterministic training sequence, thereby improving the accuracy of quantum-signal equalization. This approach avoids the need for a substantial increase in the transmitted training-symbol amplitude, reducing quantization-related degradation of the quantum signal associated with the finite resolution of the digital-to-analog converter (DAC) and analog-to-digital converter (ADC), as well as crosstalk induced by strong training symbols. Meanwhile, the effective training-sequence SNR can also be flexibly adjusted to accommodate different link conditions.

\section*{Acknowledgements}

We acknowledge financial support from the National Cryptologic Science Fund of China (Grants No. 2025NCSF02050, 2025NCSF02052, 2025NCSF02053), the National Natural Science Foundation of China (Grants No. U24B20135, U25B2014, 62471446), the Sichuan Science and Technology Program (Grants No. 2026QYTQ0002, 2026NSFSC0391, 2024JDDQ0008, 2026NSFSC0392, 2025ZNSFSC1473), the Basic Research Program of China (Grant No. 20253.2DZ210-010), the National Key Laboratory of Security Communication Foundation (Grant No. 6142103042504).

\section*{Author contributions}

B. Xu and Y. Zhang conceived the study. Y. Pan and X. Xu developed the experimental systems and performed the measurements with assistance from H. Wang. J. Mi and Y. Bian designed the protocol and performed the simulations, with input from L. Fan, J. Yang, and Y. Shao. Y. Pan and L. Jiang developed and optimized the digital signal processing (DSP) algorithms. J. Mi and Y. Li analyzed the experimental data with contributions from W. Huang, and S. Yu. Y. Pan and J. Mi drafted the manuscript with input from all authors. L. Yan provided scientific guidance, coordinated the research, and critically revised the manuscript. B. Xu and Y. Zhang supervised the study. All authors reviewed and approved the final manuscript. Y. Pan and J. Mi contributed equally to this work.

\begingroup
\setlength{\parindent}{0pt}
\setlength{\parskip}{0.65\baselineskip}
\section*{Additional information}
\noindent\textbf{Data availability:} The data supporting the findings of this study are available within the Article and its Supplementary Information and from the corresponding authors upon reasonable request.

\noindent\textbf{Code availability:} The code supporting the data processing and analysis will be made available in a public repository upon publication.

\noindent\textbf{Competing interests:} The authors declare no competing interests.
\par
\endgroup

\balance
\begingroup
\let\manuscriptbibitem\bibitem
\renewcommand{\bibitem}[1]{%
  \ifstrequal{#1}{fossier2009improvement}{\interlinepenalty=0}{}%
  \manuscriptbibitem{#1}}
\bibliography{apssamp}
\endgroup

\end{document}